\documentclass[journal]{IEEEtran}

\usepackage[utf8]{inputenc}
\usepackage[T1]{fontenc}
\usepackage{cite}
\usepackage{amsmath,amssymb,amsfonts}
\usepackage{graphicx}
\graphicspath{{./figures/}}
\usepackage{array}
\usepackage{booktabs}
\usepackage{microtype}
\usepackage[hidelinks]{hyperref}

\begin{document}
\bstctlcite{IEEEexample:BSTcontrol}

\title{A Continuous-Field 2D Geometric Framework for Adiabatic Interlayer Waveguide Couplers}

\author{Xinyu~Tan,
        Wenfeng~Wang,
        Qiaoliang~Zhou,
        Haoyang~Fu,
        Jiang~Zhao,
        Kuang~Peng,
        and~Jun~Zhang% <-this % stops a space
\thanks{Manuscript prepared for submission to the IEEE Journal of Lightwave Technology (JLT). Color versions of one or more figures in this article are available online. This article has supplementary downloadable material available at [URL Placeholder], provided by the authors. \textit{(Corresponding author: Wenfeng Wang.)}}% <-this % stops a space
\thanks{Xinyu Tan, Haoyang Fu, Jiang Zhao, Kuang Peng, and Jun Zhang are with the School of Integrated Circuits, Hubei University, Wuhan 430062, China.}% <-this % stops a space
\thanks{Wenfeng Wang is with the School of Integrated Circuits, Hubei University, Wuhan 430062, China, also with the Yangtze Laboratory, Wuhan 430205, China, and also with GRG Metrology \& Test, Wuhan 430022, China (e-mail: w.wang@hubu.edu.cn).}% <-this % stops a space
\thanks{Qiaoliang Zhou is with the School of Information Engineering, Jingzhou University, Jingzhou, Hubei 434020, China.}}

\markboth{IEEE Journal of Lightwave Technology}%
{Tan \MakeLowercase{\textit{et al.}}: Continuous-Field 2D Geometric Framework for Adiabatic Interlayer Waveguide Couplers}

\maketitle

\begin{abstract}
Compact adiabatic $\mathrm{Si}_3\mathrm{N}_4$/$\mathrm{Si}$ interlayer waveguide couplers require coordinated shaping of both core widths. Conventional designs fix a 1D width trajectory and shape only the longitudinal taper rate, while truncated supermode models neglect cladding radiation. We present a continuous-field geometric framework using the transverse magnetic field ($\mathbf{H}_t$) to unify 2D geodesic routing, constant-speed parameterization, and mask-compatible piecewise-linear realization. Because $\mathbf{H}_t$ is continuous across dielectric interfaces, the resulting metric over the 2D width space tracks guided-mode coupling without mode truncation while retaining sensitivity to cladding radiation. The optimal normalized 2D geodesic is independent of device length and reduces the adiabatic cost by more than $3\times$ relative to a linear taper. Closed-form segment allocation and local corner filleting then yield a compact five-segment coupler. Full-vector 3D eigenmode expansion (EME) and open-boundary 3D finite-difference time-domain (FDTD) simulations confirm that truncated three-mode optimization steers the trajectory into a weakly confined region, where transmission drops from $99.43\%$ in EME to $93.6\%$ in FDTD. With the proposed framework, a $30\,\mu\mathrm{m}$-long five-segment coupler achieves an insertion loss below $0.05\,\mathrm{dB}$ and back-reflection below $-42.5\,\mathrm{dB}$ across $1500\text{--}1600\,\mathrm{nm}$. It maintains $< 0.05\,\mathrm{dB}$ insertion loss at $1550\,\mathrm{nm}$ for width biases of $\pm 15\,\mathrm{nm}$ and interlayer gap variations of $\pm 50\,\mathrm{nm}$, with polarization crosstalk $< -30.7\,\mathrm{dB}$ for lateral offsets up to $100\,\mathrm{nm}$.
\end{abstract}


\IEEEpeerreviewmaketitle

% =========================================================================
\section{Introduction}
% =========================================================================

\IEEEPARstart{M}{onolithic} multilayer photonic integrated circuits combine low-loss silicon nitride ($\mathrm{Si}_3\mathrm{N}_4$) routing layers with high-index-contrast silicon ($\mathrm{Si}$) active layers for optical interconnects, microwave photonics, and programmable processors~\cite{ref1,ref2,ref3,ref4}. Vertical interlayer couplers bridging these layers across a $\mathrm{SiO}_2$ spacer must provide low loss, minimal back-reflection, broad bandwidth, and strong tolerance to foundry variations~\cite{ref1,ref2,ref3,ref4,ref5,ref6}.

Because resonant directional and grating couplers are sensitive to wavelength and fabrication bias~\cite{ref6}, inverse-taper adiabatic couplers remain preferred for broadband operation~\cite{ref1,ref2,ref3,ref5}. Classical adiabaticity shows that non-adiabatic loss scales inversely with the squared taper length~\cite{ref7,ref8,ref9}. Fast quasiadiabatic dynamics (FAQUAD)~\cite{ref10}, adiabaticity engineering~\cite{ref11}, adiabatic mode-evolution and waveguide optimization~\cite{ref12,ref13,ref14}, and compact broadband or inverse-designed adiabatic couplers~\cite{ref15,ref16,ref17,ref18} shorten transitions by tailoring local coupling. More generally, Fubini--Study geometry~\cite{ref19} and adiabatic geodesics~\cite{ref20} provide a geometric basis for trajectory design.

For dual-width interlayer couplers parameterized by $\mathbf{q}(x) = (w_1(x), w_2(x))^T$, existing methods face three limitations. First, FAQUAD and rate-shaping methods fix a 1D width path and optimize only the longitudinal rate, foregoing 2D routes that bypass narrow mode splittings or weak confinement. Second, truncated coupled-mode metrics tracking only two or three guided supermodes can steer a 2D optimizer into narrow, weakly confined regions where discrete overlap appears small, creating a false optimum with severe cladding radiation. Third, continuous optimal profiles complicate mask parameterization, whereas uniform piecewise-linear tapers introduce both chord error and sharp-corner scattering.

To overcome these limitations, we present a continuous-field geometric framework based on the transverse magnetic field ($\mathbf{H}_t$). First, we formulate a truncation-free upper-bound metric directly from the continuous $\mathbf{H}_t$ field to avoid sidewall electric-field discontinuities, and compare it with forward Poynting metrics. Second, we derive length-independent 2D geodesics with constant-speed pacing, separating 1D rate shaping from 2D width routing. Third, we realize a mask-compatible five-segment coupler via closed-form segment allocation and smooth corner filleting, separating chord error from corner scattering. Fourth, we validate the designs with full-cross-section 3D eigenmode expansion (EME) and open-boundary 3D finite-difference time-domain (FDTD) simulations, confirming that the continuous-$\mathbf{H}_t$ metric suppresses the excess cladding radiation of truncated three-mode optimization while achieving a compact $30\,\mu\mathrm{m}$, broadband, fabrication-tolerant coupler. Formal proofs, solver configurations, and extended verifications are provided in Sections~S1--S5 of the Supplementary Material.

% =========================================================================
\section{Waveguide Platform and Continuous-\texorpdfstring{$\mathbf{H}_t$}{Ht} Geometric Metric}
% =========================================================================

\subsection{Bilayer Waveguide Platform and Modal Properties}

\begin{figure*}[!t]
\centering
\includegraphics[width=0.92\textwidth]{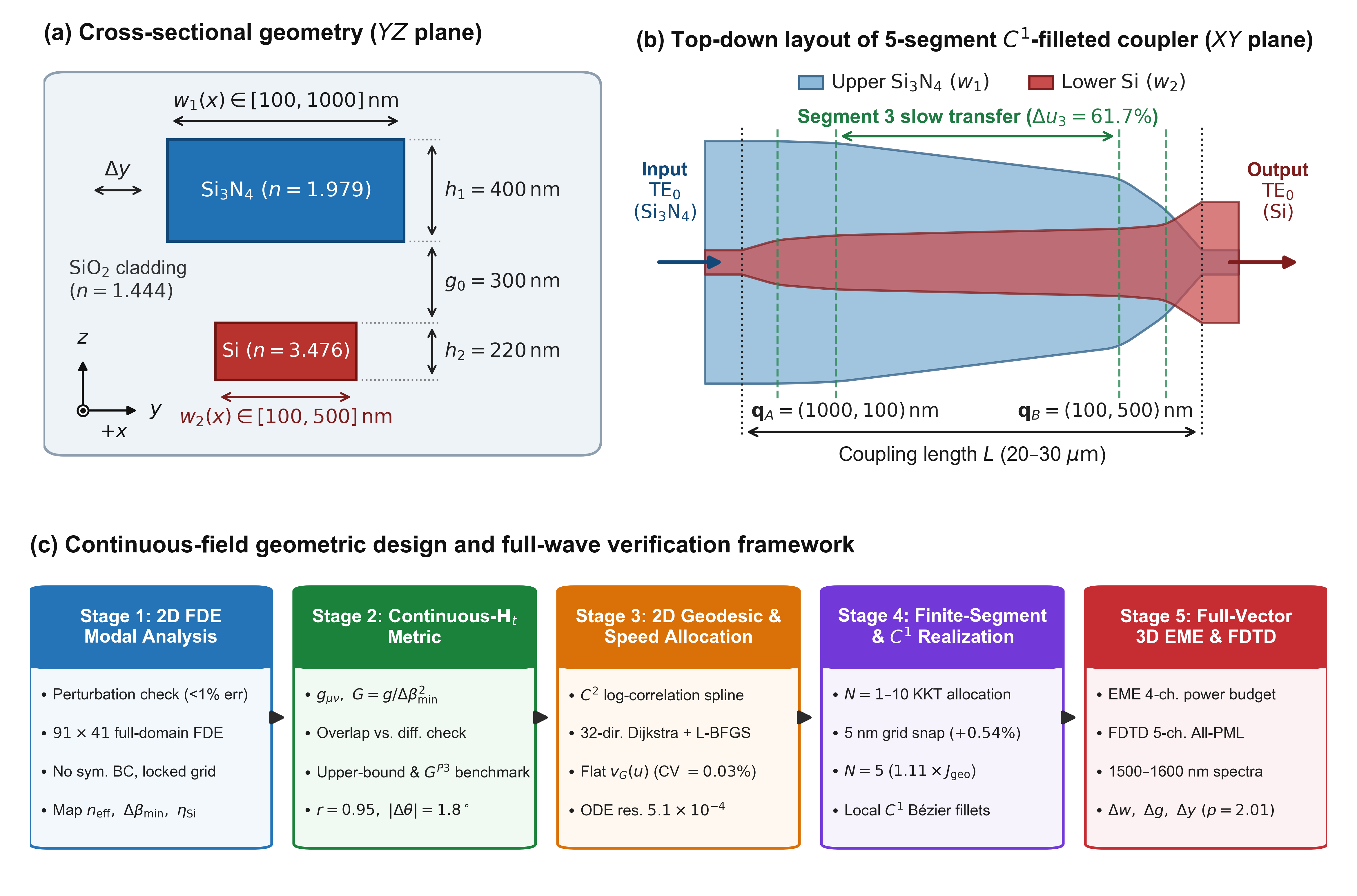}
\caption{Bilayer $\mathrm{Si}_3\mathrm{N}_4/\mathrm{Si}$ adiabatic coupler architecture and workflow. (a) Transverse $YZ$ cross section showing layer thicknesses ($h_1 = 400\,\mathrm{nm}$, $g_0 = 300\,\mathrm{nm}$, $h_2 = 220\,\mathrm{nm}$), local widths $w_1(x)$ and $w_2(x)$, refractive indices, and lateral misalignment $\Delta y$. (b) Top-down $XY$ layout of the five-segment coupler transitioning from $\mathbf{q}_A = (1000, 100)\,\mathrm{nm}$ to $\mathbf{q}_B = (100, 500)\,\mathrm{nm}$, with Segment~3 occupying $\Delta u_3 = 61.7\%$ of $L$. (c) Five-stage continuous-$\mathbf{H}_t$ design and 3D full-wave verification workflow.}
\label{fig:device}
\end{figure*}

We assume time-harmonic propagation $e^{-i\omega t + i\beta x}$ along $+x$ at $\lambda_0 = 1.55\,\mu\mathrm{m}$ in lossless, non-magnetic dielectrics, with transverse coordinates $\mathbf{r}_t = (y, z)$. As shown in Fig.~\ref{fig:device}(a), the bilayer platform pairs an upper $\mathrm{Si}_3\mathrm{N}_4$ strip ($h_1 = 400\,\mathrm{nm}$) with a lower $\mathrm{Si}$ strip ($h_2 = 220\,\mathrm{nm}$), separated by a $g_0 = 300\,\mathrm{nm}$ $\mathrm{SiO}_2$ spacer inside uniform $\mathrm{SiO}_2$ cladding. Constant refractive indices at $\lambda_0 = 1.55\,\mu\mathrm{m}$ are used across all solvers to isolate structural dispersion: $n_{\mathrm{Si}} = 3.476$, $n_{\mathrm{Si}_3\mathrm{N}_4} = 1.979$, and $n_{\mathrm{SiO}_2} = 1.444$. Fig.~\ref{fig:device}(b) shows the five-segment coupler layout and Fig.~\ref{fig:device}(c) outlines the five-stage workflow (complete solver configurations are listed in Table~S1).

Along a coupler of length $L$, the core widths $\mathbf{q}(x) = (w_1(x), w_2(x))^T$ lie in $\mathcal{D} = [100, 1000]\,\mathrm{nm} \times [100, 500]\,\mathrm{nm}$, with $100\,\mathrm{nm}$ minimum tip width. Defining the lower-core power fraction $\eta_{\mathrm{Si}} \equiv P_{\mathrm{Si}} / (P_{\mathrm{Si}} + P_{\mathrm{SiN}})$, the coupler transitions from the $\mathrm{Si}_3\mathrm{N}_4$-localized input $\mathbf{q}_A = (1000, 100)\,\mathrm{nm}$ ($\eta_{\mathrm{Si}} = 0.17\%$) to the $\mathrm{Si}$-localized output $\mathbf{q}_B = (100, 500)\,\mathrm{nm}$ ($\eta_{\mathrm{Si}} = 99.99\%$) over the monotonic trajectory set
\begin{multline}
\mathcal{P}_{\mathrm{2D}} = \biggl\{\mathbf{q}: [0, L] \to \mathcal{D} \;\Big|\; \mathbf{q}(0) = \mathbf{q}_A,\; \mathbf{q}(L) = \mathbf{q}_B, \\
\frac{dw_1}{dx} \le 0,\; \frac{dw_2}{dx} \ge 0\biggr\}.
\label{eq:feasible}
\end{multline}

Near phase matching, the $\mathrm{Si}_3\mathrm{N}_4$ and $\mathrm{Si}$ waveguide modes hybridize into an avoided crossing formed by the fundamental in-phase quasi-TE supermode $\Phi_+(\mathbf{q})$ and the anti-phase supermode $\Phi_-(\mathbf{q})$. Non-adiabatic power transfer therefore occurs primarily between these two modes. All 2D FDE, 3D EME, and 3D FDTD simulations model the full transverse cross section without symmetry boundary conditions.

\begin{figure}[!t]
\centering
\includegraphics[width=0.96\columnwidth]{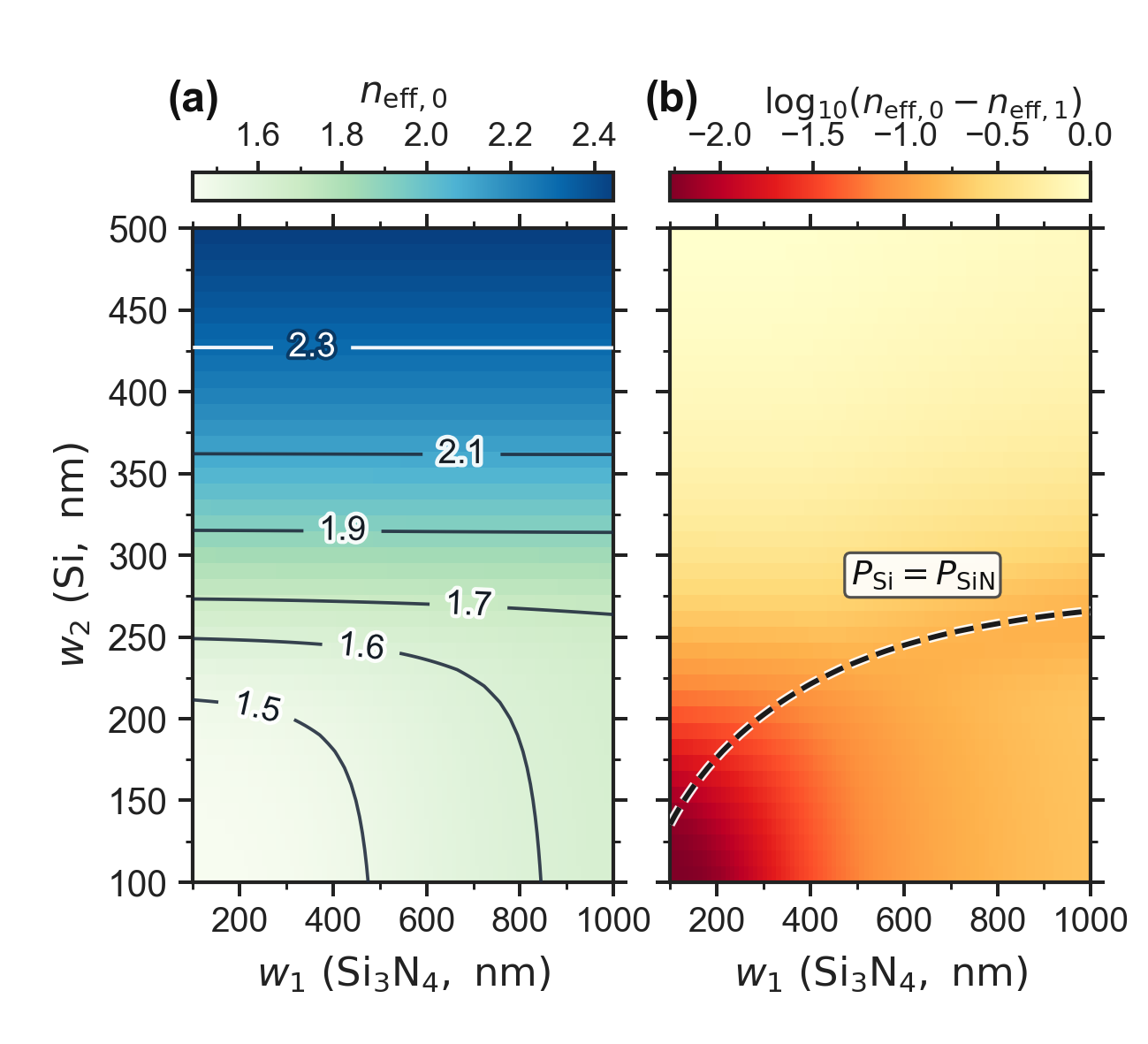}
\caption{Full-cross-section 2D FDE modal manifold across the $91 \times 41$ width grid at $\lambda_0 = 1.55\,\mu\mathrm{m}$. (a) Effective index $n_{\mathrm{eff},0}(w_1, w_2)$ of the fundamental quasi-TE supermode $\Phi_+$. (b) Logarithmic effective-index gap $\log_{10}(n_{\mathrm{eff},0} - n_{\mathrm{eff},1})$ to the nearest competing mode, with the equal-power contour $P_{\mathrm{Si}} = P_{\mathrm{SiN}}$ (dashed) tracing the avoided-crossing valley.}
\label{fig:modes}
\end{figure}

We map $\mathcal{D}$ on a $91 \times 41$ grid ($\Delta w = 10\,\mathrm{nm}$) using a fixed $267 \times 155$ FDE mesh over $[-6, 6]^2\,\mu\mathrm{m}^2$ to avoid field interpolation error. Across the full grid, $\Phi_+$ remains non-degenerate ($>94\%$ TE) with smooth $n_{\mathrm{eff},0} \in [1.444, 2.445]$ (Fig.~\ref{fig:modes}(a)). Every monotonic path from $\mathbf{q}_A$ to $\mathbf{q}_B$ crosses the avoided-crossing valley around $P_{\mathrm{Si}} = P_{\mathrm{SiN}}$ (Fig.~\ref{fig:modes}(b)), where $\Delta\beta_{\min}(\mathbf{q}) = k_0 (n_{\mathrm{eff},0} - n_{\mathrm{eff},1})$ narrows sharply ($k_0 = 2\pi/\lambda_0$). Toward $(100, 100)\,\mathrm{nm}$, both cores lose confinement toward cladding cutoff ($n_{\mathrm{eff},0} \to 1.444$); outside this extreme corner, $97.8\%$ of grid points confine $>99.9\%$ of their power inside $[-5, 5]^2\,\mu\mathrm{m}^2$ (Fig.~S1).

\subsection{Continuous-\texorpdfstring{$\mathbf{H}_t$}{Ht} Upper-Bound Metric}

By first-order adiabatic perturbation theory~\cite{ref21,ref22} (Section~S1.2), local width changes couple $\Phi_+(\mathbf{q})$ into both discrete guided supermodes and the cladding radiation continuum, scaled inversely by $(\beta_+ - \beta_m)$. Explicitly integrating the radiation continuum across $\mathcal{D}$ is impractical, whereas truncating to $M$ discrete modes misses radiation leakage near cutoff and introduces discontinuities when tracked modes cross in index.

To obtain a smooth, truncation-free metric from $\Phi_+$ alone, we exploit magnetic-field continuity across dielectric interfaces ($\mu_r = 1$). Unlike the transverse electric field $\mathbf{E}_{+,t}$, whose normal component jumps at sidewalls and produces moving-boundary singularities in $\partial_\mu \mathbf{E}_{+,t}$~\cite{ref23} (Section~S1.3, Table~S2), both components of the transverse magnetic field $\mathbf{H}_{+,t}(\mathbf{r}_t; \mathbf{q}) = (H_{+,y}, H_{+,z})^T$ remain continuous across all interfaces, so $\partial_\mu \mathbf{H}_{+,t}$ stays finite and square-integrable without regularization. Evaluating $\mathbf{H}_{+,t}$ on a fixed $(y, z)$ grid directly captures vertical mode migration between cores. We define the normalized state $|\psi_+(\mathbf{q})\rangle$ and inner product $\langle\phi|\psi\rangle_H$ as
\begin{align}
|\psi_+(\mathbf{q})\rangle &\equiv \frac{\mathbf{H}_{+,t}(\mathbf{r}_t; \mathbf{q})}{\|\mathbf{H}_{+,t}(\mathbf{r}_t; \mathbf{q})\|_{L^2}}, \nonumber \\
\langle\phi|\psi\rangle_H &\equiv \iint_{\mathbb{R}^2} \mathbf{H}_{\phi,t}^*(\mathbf{r}_t)\cdot\mathbf{H}_{\psi,t}(\mathbf{r}_t)\,dy\,dz,
\label{eq:norm_inner}
\end{align}
with $\|\mathbf{H}_{+,t}\|_{L^2} = \sqrt{\langle\mathbf{H}_{+,t}|\mathbf{H}_{+,t}\rangle_H}$.

With $\partial_\mu \equiv \partial/\partial w_\mu$ ($\mu, \nu \in \{1, 2\}$) and the orthogonal projector $\hat{Q}(\mathbf{q}) = \hat{I} - |\psi_+(\mathbf{q})\rangle\langle\psi_+(\mathbf{q})|$, projecting $|\partial_\mu \psi_+\rangle$ onto $\hat{Q}$ strips arbitrary solver phase $e^{i\theta(\mathbf{q})}$ and accounts simultaneously for all discrete supermodes and the radiation continuum. Weighting the Fubini--Study tensor $g_{\mu\nu}$~\cite{ref19} by the squared minimum gap $\Delta\beta_{\min} = \beta_+ - \beta_1 > 0$ yields the $2 \times 2$ dimensionless adiabatic cost tensor $G$ (with components $G_{\mu\nu}$):
\begin{equation}
g_{\mu\nu}(\mathbf{q}) \equiv \operatorname{Re}\langle\partial_\mu \psi_+ | \hat{Q} | \partial_\nu \psi_+\rangle_H, \quad G_{\mu\nu}(\mathbf{q}) \equiv \frac{g_{\mu\nu}(\mathbf{q})}{[\Delta\beta_{\min}(\mathbf{q})]^2}.
\label{eq:metric_def}
\end{equation}
Because $\langle\cdot|\cdot\rangle_H$ weights $\mathbf{H}_t$ uniformly rather than by local wave impedance, $G$ is a continuous proxy metric rather than an exact Poynting tensor. Crucially, it forms a strict upper bound on any $M$-mode truncated $L^2(\mathbf{H}_t)$ metric along every width direction $\mathbf{v}$, since replacing each $(\beta_+ - \beta_m)^2$ by $\Delta\beta_{\min}^2$ and summing over $\hat{Q}$ can only increase $\mathbf{v}^T G \mathbf{v}$ (Section~S2.1, Table~S3).

For comparison, we also evaluate the $M$-mode forward Poynting metrics $G^{PM}$ (with components $G_{\mu\nu}^{PM}$) for $M = 1$ (conventional two-supermode coupling to the nearest competing mode) and $M = 3$ (coupling to the three nearest forward competing modes), along with the gap-bounded three-mode metric $\bar{G}_{\mu\nu}^{P3} \equiv \sum_{m=1}^{3} \operatorname{Re}(\kappa_{m+,\mu}^*\kappa_{m+,\nu}) / \Delta\beta_{\min}^2$:
\begin{align}
G_{\mu\nu}^{PM}(\mathbf{q}) &= \sum_{m=1}^{M}\frac{\operatorname{Re}(\kappa_{m+,\mu}^*\kappa_{m+,\nu})}{(\beta_+ - \beta_m)^2}, \nonumber \\
\kappa_{m+,\mu}(\mathbf{q}) &\equiv \langle\Phi_m(\mathbf{q})|\partial_\mu\Phi_+(\mathbf{q})\rangle_P.
\label{eq:poynting_metric}
\end{align}
On the $91 \times 41$ grid, $g_{\mu\nu}$ is computed from a four-neighbor phase-aligned centered-difference Gram matrix (guaranteeing positive semidefiniteness) and independently verified against an eight-neighbor phase-free squared-overlap estimator, showing $<2\%$ mesh sensitivity and $O(\Delta w^2)$ convergence (Section~S2.2, Table~S4). Over the entire grid, $G$ remains strictly positive definite (minimum eigenvalue $\lambda_{\min} \ge 2.19\times 10^{-6}$), maintains a Poynting orthogonality residual $\le 2.24\times 10^{-3}$, and varies smoothly without truncation seams (Fig.~S2).

\subsection{Consistency With Poynting Mode-Coupling Metrics}

\begin{figure}[!t]
\centering
\includegraphics[width=0.96\columnwidth]{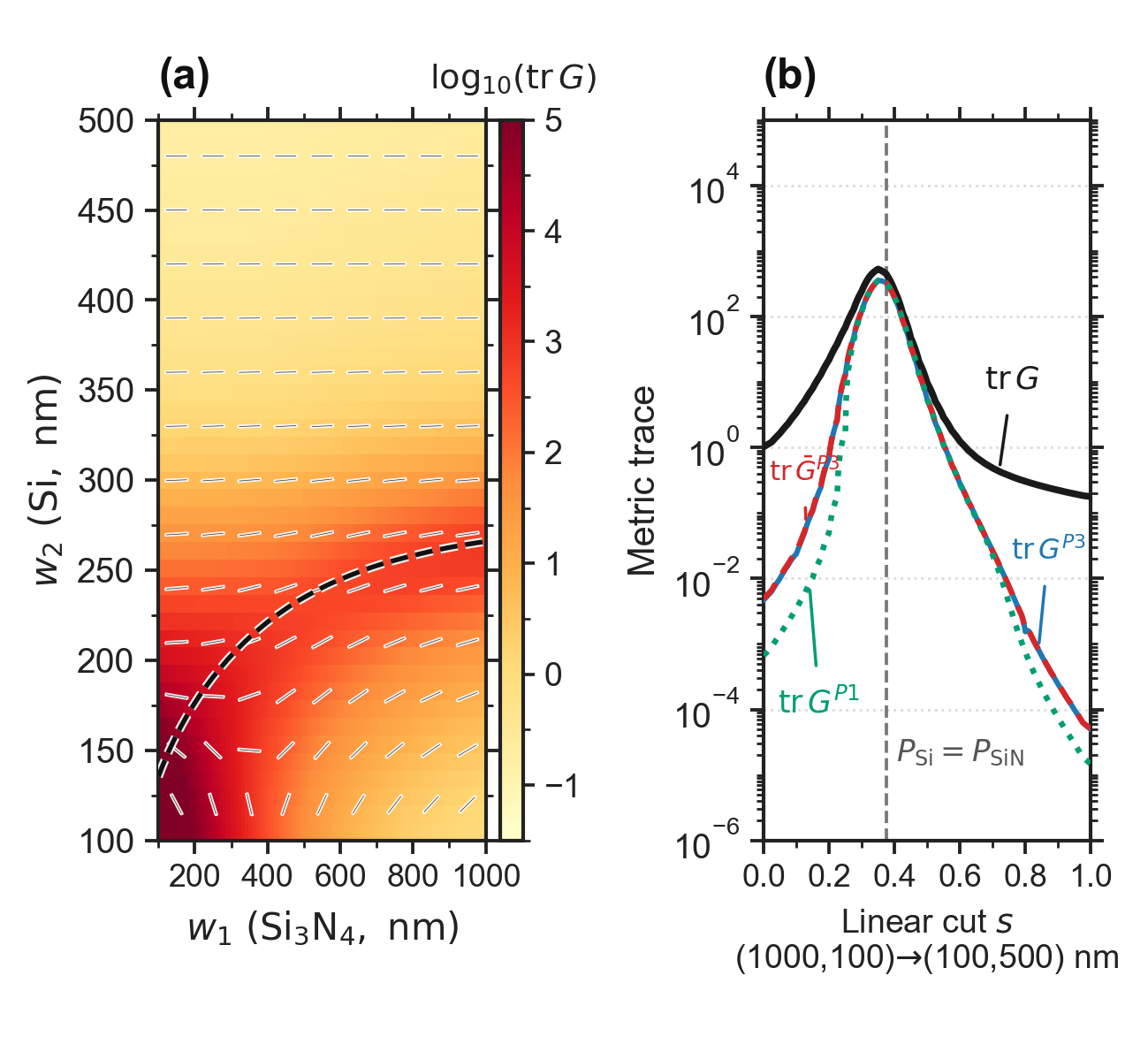}
\caption{Comparison of $G$ with discrete Poynting metrics. (a) Trace map $\log_{10}(\mathrm{tr}\,G)$ overlaid with minimum-eigenvalue eigenvectors (locally lowest-cost direction) and the equal-power ridge $P_{\mathrm{Si}} = P_{\mathrm{SiN}}$ (dashed). (b) Metric traces ($\mathrm{tr}\,G$, $\mathrm{tr}\,\bar{G}^{P3}$, $\mathrm{tr}\,G^{P3}$, $\mathrm{tr}\,G^{P1}$) along the linear diagonal cut $s \in [0, 1]$ from $\mathbf{q}_A$ to $\mathbf{q}_B$, peaking together at $P_{\mathrm{Si}} = P_{\mathrm{SiN}}$ ($s \approx 0.37$).}
\label{fig:metrics}
\end{figure}

Fig.~\ref{fig:metrics} compares $G$ with $G^{P3}$ and $G^{P1}$. The trace $\mathrm{tr}\,G = G_{11} + G_{22} = \lambda_{\max} + \lambda_{\min}$ (with eigenvalues $\lambda_{\max} \ge \lambda_{\min} > 0$) measures total local sensitivity to width changes, while the minimum-eigenvalue eigenvector (segments in Fig.~\ref{fig:metrics}(a)) indicates the locally lowest-cost direction. Over the full parameter space, $\log_{10}(\mathrm{tr}\,G)$ correlates closely with $\log_{10}(\mathrm{tr}\,G^{P3})$ (Pearson $r = 0.948$, Spearman $\rho = 0.958$; Fig.~S3). Equally important for 2D routing, the angle difference $|\Delta\theta_{\mathrm{eig}}|$ between the principal eigenvectors of $G$ and $G^{P3}$ has a global median of $1.77^\circ$, tightening to $1.34^\circ$ inside the $10\%\text{--}90\%$ power-transfer band and $0.98^\circ$ on the avoided-crossing ridge ($0.35 \le \eta_{\mathrm{Si}} \le 0.65, w_1 \ge 300\,\mathrm{nm}$), showing that both metrics prescribe nearly identical lowest-cost steering directions.

The difference in absolute magnitude between $G$ and the truncated metrics reflects the physical transition between guided-mode coupling and cladding radiation. Along the diagonal cut $s \in [0, 1]$ (Fig.~\ref{fig:metrics}(b)), all four traces peak together at the avoided-crossing ridge $P_{\mathrm{Si}} = P_{\mathrm{SiN}}$ ($s \approx 0.37$), where two-supermode coupling dominates (median $G^{P1}/G^{P3} = 0.994$) and the guided three-mode share $G^{P3}/G$ reaches $0.653$. Away from the ridge---especially in narrow, weakly confined regions ($w_1 < 400\,\mathrm{nm}$ and near $s \to 0, 1$)---discrete coupling weakens while field expansion into the cladding increases, causing the truncated metrics to fall sharply below $G$ (global median $G^{P3}/G = 0.054$) and exhibit mode-switching artifacts (Fig.~S2, Fig.~S3). Because $G$ retains this cladding-continuum penalty rather than collapsing in weakly confined regions, it prevents 2D optimization from steering toward cutoff.

% =========================================================================
\section{2D Geodesic Trajectory Optimization and Five-Segment Realization}
% =========================================================================

\subsection{Constrained 2D Geodesic Trajectory Optimization}

With normalized axial coordinate $u = x/L \in [0, 1]$ ($\tilde{\mathbf{q}}(u) = \mathbf{q}(uL)$), the length-averaged adiabatic cost is
\begin{align}
\bar{J}[\mathbf{q}, L] &\equiv \frac{1}{L}\int_0^L \left(\frac{d\mathbf{q}}{dx}\right)^T G(\mathbf{q})\,\frac{d\mathbf{q}}{dx}\,dx \nonumber \\
&= \frac{1}{L^2}\int_0^1 \left(\frac{d\tilde{\mathbf{q}}}{du}\right)^T G\!\big(\tilde{\mathbf{q}}(u)\big)\,\frac{d\tilde{\mathbf{q}}}{du}\,du \equiv \frac{1}{L^2} J[\tilde{\mathbf{q}}].
\label{eq:cost_func}
\end{align}
Because $L^{-2}$ factors out, the optimal normalized profile $\tilde{\mathbf{q}}^*(u)$ minimizing $J[\tilde{\mathbf{q}}]$ (in $\mu\mathrm{m}^2$) is independent of device length $L$ (Section~S3.1). Defining the local geometric speed $v_G(u) \equiv \sqrt{(d\tilde{\mathbf{q}}/du)^T G(\tilde{\mathbf{q}})(d\tilde{\mathbf{q}}/du)}$ and geodesic arc length $\mathcal{S}_{\mathrm{tot}} \equiv \int_0^1 v_G(u)\,du$, the Cauchy--Schwarz inequality yields
\begin{equation}
J[\tilde{\mathbf{q}}] \ge \mathcal{S}_{\mathrm{tot}}^2,
\label{eq:cauchy}
\end{equation}
with equality when $v_G(u) = \mathcal{S}_{\mathrm{tot}}$ is constant. For any fixed 2D curve $\mathbf{q}(s)$ ($s \in [0, 1]$), constant-speed longitudinal pacing follows by inverting
\begin{equation}
u^*(s) = \frac{1}{\mathcal{S}_{\mathrm{tot}}}\int_0^s \sqrt{\mathbf{q}'(s')^T G(\mathbf{q}(s'))\,\mathbf{q}'(s')}\,ds'.
\label{eq:reparam}
\end{equation}
Minimizing $J$ over $\mathcal{P}_{\mathrm{2D}}$ thus combines 2D geodesic routing (reducing $\mathcal{S}_{\mathrm{tot}}$) with 1D constant-speed pacing (flattening $v_G$).

\begin{figure}[!t]
\centering
\includegraphics[width=0.96\columnwidth]{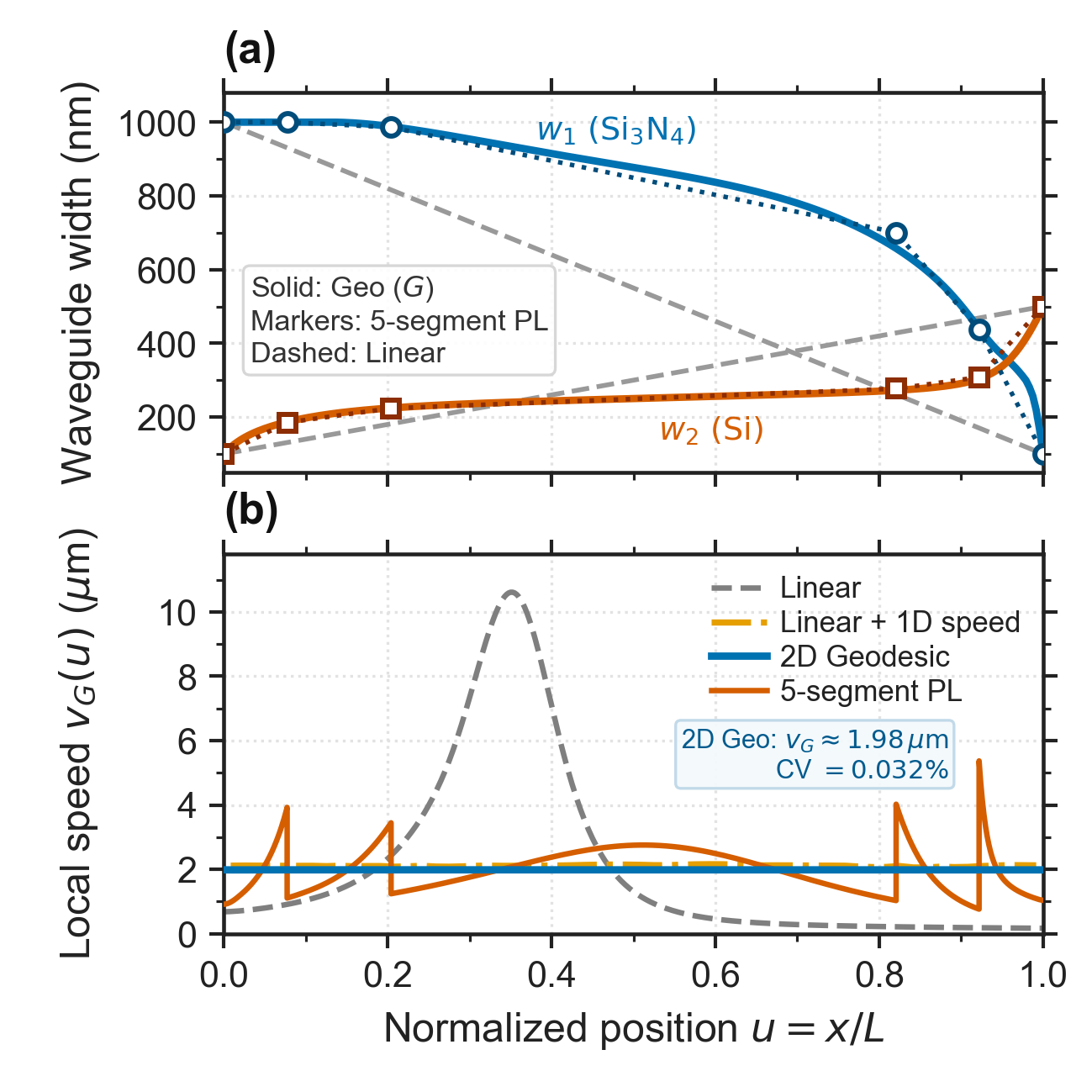}
\caption{Axial width profiles and constant-speed verification. (a) Width profiles $w_1(u)$ and $w_2(u)$ of Geo ($G$), 5-segment PL, and the linear taper. (b) Local geometric speed $v_G(u)$, flattening the $10.5\,\mu\mathrm{m}$ linear peak to a constant $1.98\,\mu\mathrm{m}$ (coefficient of variation $\mathrm{CV} = 0.032\%$) for Geo ($G$), while sharp PL-5 vertices produce localized spikes.}
\label{fig:profiles}
\end{figure}

We interpolate $G(\mathbf{q})$ smoothly via positive-definite log-correlation bicubic splines, initialize the path with a 32-direction Dijkstra search, and refine $J$ via analytical-gradient L-BFGS-B up to $240$ segments (Sections~S3.2--S3.3). The converged geodesic satisfies the optimality conditions with nearly constant speed $v_G(u) \approx 1.98\,\mu\mathrm{m}$ ($0.032\%$ relative RMS variation) and a median Euler--Lagrange relative residual of $5.06\times 10^{-4}$ (Fig.~\ref{fig:profiles}(b), Fig.~S4).

\begin{figure}[!t]
\centering
\includegraphics[width=0.96\columnwidth]{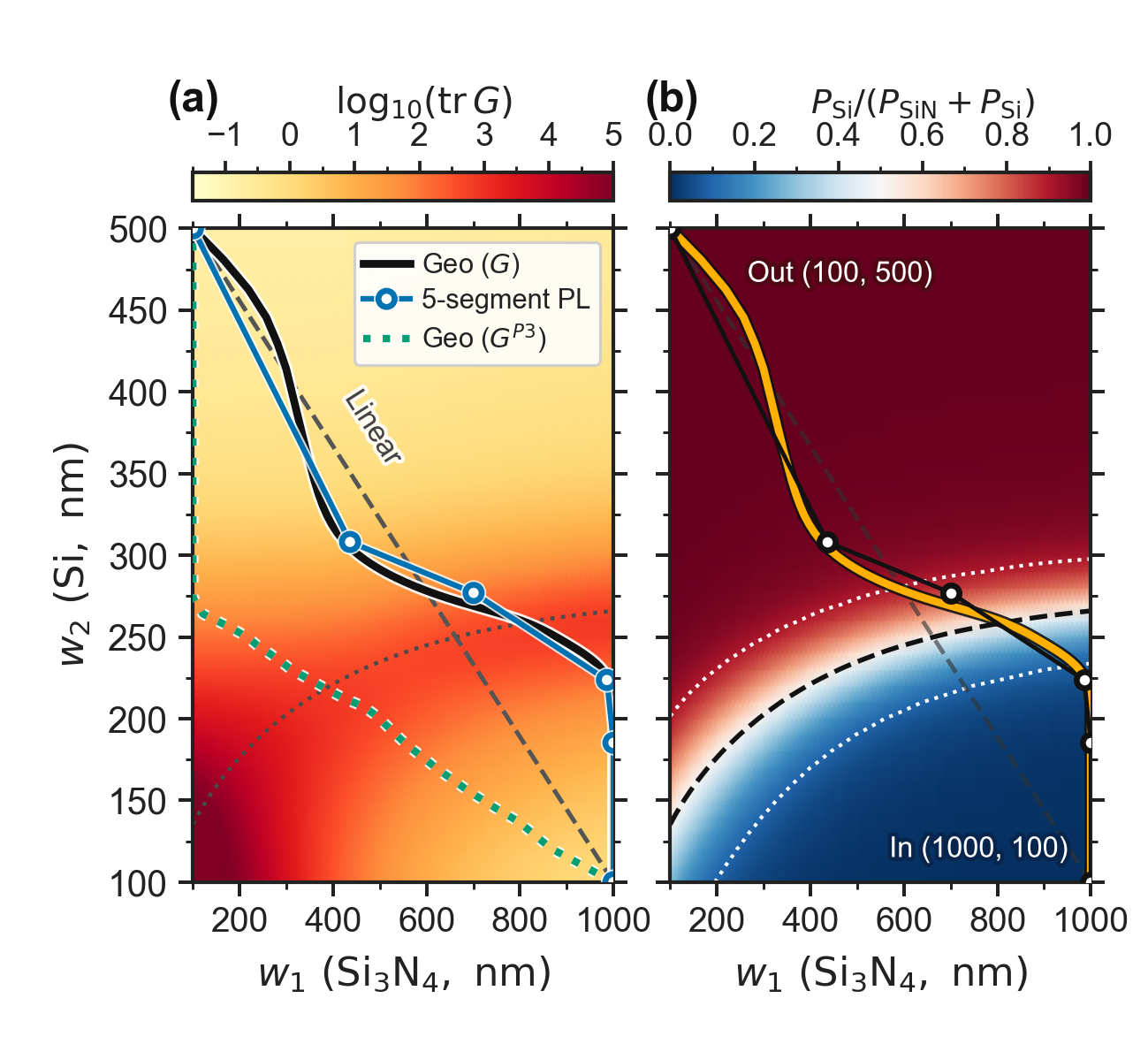}
\caption{Synthesized 2D trajectories on the width parameter space. (a) Linear (dashed), Geo ($G$) (solid black), 5-segment PL (blue with nodes), and Geo ($G^{P3}$) (green dotted) overlaid on $\log_{10}(\mathrm{tr}\,G)$. (b) Geo ($G$) and 5-segment PL overlaid on $\eta_{\mathrm{Si}} = P_{\mathrm{Si}}/(P_{\mathrm{SiN}}+P_{\mathrm{Si}})$ with $10\%$, $50\%$, and $90\%$ contours.}
\label{fig:trajectories}
\end{figure}

Figs.~\ref{fig:trajectories} and~\ref{fig:profiles} separate the gains of 1D taper-rate shaping from 2D routing. Guided by Fig.~\ref{fig:metrics}(a), Geo ($G$) avoids the weakly confined corner and divides into three phases: boundary-clamped $\mathrm{Si}$ widening ($w_1 = 1000\,\mathrm{nm}$, $w_2 \to 209.3\,\mathrm{nm}$ for $u \le 0.133$), slow dual-width evolution across the well-confined right flank of the avoided crossing, and rapid post-transfer decoupling. Under $G$, the linear taper incurs $J = 12.67\,\mu\mathrm{m}^2$ with a $v_G \approx 10.5\,\mu\mathrm{m}$ peak at $u \approx 0.35$. Applying 1D constant-speed pacing along the straight diagonal (Linear-1D) cuts $J$ by $2.84\times$ to $4.46\,\mu\mathrm{m}^2$, and full 2D routing (Geo ($G$)) adds a further $1.13\times$ reduction to $3.93\,\mu\mathrm{m}^2$ ($3.22\times$ total reduction, or $1.8\times$ shorter $L$ at equal $\bar{J}$). Conversely, optimizing under truncated $G^{P3}$ pulls Geo ($G^{P3}$) into the weakly confined lower-left corner (Fig.~\ref{fig:trajectories}(a)): although $J(G^{P3})$ falls to $0.37\,\mu\mathrm{m}^2$, its radiation-inclusive cost $J(G)$ rebounds to $10.95\,\mu\mathrm{m}^2$, nearly matching the linear taper.

\subsection{Five-Segment KKT Allocation and \texorpdfstring{$C^1$}{C1} Corner Filleting}

To simplify mask layout, we discretize the geodesic into $N$ linear taper segments joining monotonic vertices $\mathbf{q}_0, \dots, \mathbf{q}_N$ with steps $\Delta\mathbf{q}_i = \mathbf{q}_i - \mathbf{q}_{i-1}$ and fractional lengths $\Delta u_i = L_i/L$ ($\sum \Delta u_i = 1$). Equation~\eqref{eq:cost_func} becomes
\begin{align}
J_N\big(\{\mathbf{q}_i\}, \{\Delta u_i\}\big) &= \sum_{i=1}^N \frac{A_i}{\Delta u_i}, \nonumber \\
A_i &\equiv \int_0^1 \Delta\mathbf{q}_i^T\,G\big(\mathbf{q}_{i-1} + \tau\Delta\mathbf{q}_i\big)\,\Delta\mathbf{q}_i\,d\tau.
\label{eq:pl_cost}
\end{align}
Minimizing~\eqref{eq:pl_cost} for fixed vertices via the Karush--Kuhn--Tucker (KKT) condition yields closed-form segment lengths (Section~S4.1):
\begin{equation}
\Delta u_i^* = \frac{L_i^*}{L} = \frac{\sqrt{A_i}}{\sum_{j=1}^N \sqrt{A_j}}, \qquad J_N^*\big(\{\mathbf{q}_i\}\big) = \left(\sum_{i=1}^N \sqrt{A_i}\right)^2.
\label{eq:kkt}
\end{equation}

Optimizing vertices for $N = 1\dots 10$ reduces $J_N/J_{\mathrm{geo}}$ from $3.17\times$ ($N = 1$) to $1.28\times$ ($N = 3$) and $1.11\times$ ($N = 5$), before saturating at $1.06\times$ ($N = 7$) and $1.03\times$ ($N = 10$; Table~S5, Fig.~S5). At $N = 5$ (PL-5), the arc length matches the continuous geodesic within $0.13\%$, with Segment~3 assigned $61.7\%$ of $L$ across the $10\%\text{--}90\%$ power-transfer band (Table~\ref{tab:pl5}, Fig.~\ref{fig:trajectories}(b)). Rounding the interior vertices to a $5\,\mathrm{nm}$ mask grid increases $J_5$ by only $0.54\%$.

\begin{table}[!t]
\centering
\caption{Vertex Coordinates and Optimal KKT Segment Lengths of PL-5}
\label{tab:pl5}
\renewcommand{\arraystretch}{1.12}
\setlength{\tabcolsep}{5pt}
\footnotesize
\begin{tabular}{ccccc}
\toprule
\textbf{Vertex $k$} & \textbf{$u_k = x_k/L$} & \textbf{$\Delta u_k^*$} & \textbf{$w_1$ [nm]} & \textbf{$w_2$ [nm]} \\
\midrule
$0$ & $0.000$ & --- & $1000.0$ & $100.0$ \\
$1$ & $0.077$ & $0.077$ & $1000.0$ & $185.3$ \\
$2$ & $0.204$ & $0.127$ & $986.0$ & $223.7$ \\
$3$ & $0.821$ & $0.617$ & $700.7$ & $277.0$ \\
$4$ & $0.922$ & $0.101$ & $436.3$ & $308.2$ \\
$5$ & $1.000$ & $0.078$ & $100.0$ & $500.0$ \\
\bottomrule
\end{tabular}
\end{table}

Because sharp vertices cause $v_G(u)$ spikes of $3.4\text{--}5.4\,\mu\mathrm{m}$ (Fig.~\ref{fig:profiles}(b)), PL-5-Smooth rounds each interior corner with a $C^1$ quadratic B\'ezier fillet spanning $30\%$ of the shorter adjacent segment, preserving monotonicity without extra free parameters. Filleting reduces $v_G$ spikes to $2.3\text{--}2.5\,\mu\mathrm{m}$, lowers $J(G)$ from $4.39$ to $4.18\,\mu\mathrm{m}^2$ (matching sharp PL-7), and suppresses local mode-coupling peaks at $u = 0.82$ and $0.92$ (Fig.~S6).

% =========================================================================
\section{Full-Vector 3D Validation, Broadband Response, and Fabrication Tolerances}
% =========================================================================

\subsection{Full-Cross-Section 3D EME Evaluation and Smoothing Benefit}

We evaluated all trajectory designs via bidirectional full-vector 3D EME over $L \in [5, 100]\,\mu\mathrm{m}$ at $\lambda_0 = 1.55\,\mu\mathrm{m}$ ($[-6, 6]^2\,\mu\mathrm{m}^2$ perfect electric conductor (PEC) boundaries, $40$ cells, $30$ cell modes, $15$ port modes; Table~S1). Under unit Port~1 $\mathrm{TE}_0$ excitation, the normalized input power is partitioned into four channels:
\begin{equation}
1 = T_{00} + R_{\mathrm{tot}} + P_{\mathrm{clad/high}} + P_{\mathrm{rem}},
\label{eq:eme_budget}
\end{equation}
comprising Port~2 $\mathrm{TE}_0$ transmission $T_{00}$, multimode back-reflection $R_{\mathrm{tot}}$, $14$ forward higher-order/cladding modes $P_{\mathrm{clad/high}}$, and untracked residual $P_{\mathrm{rem}}$.

\begin{figure}[!t]
\centering
\includegraphics[width=0.96\columnwidth]{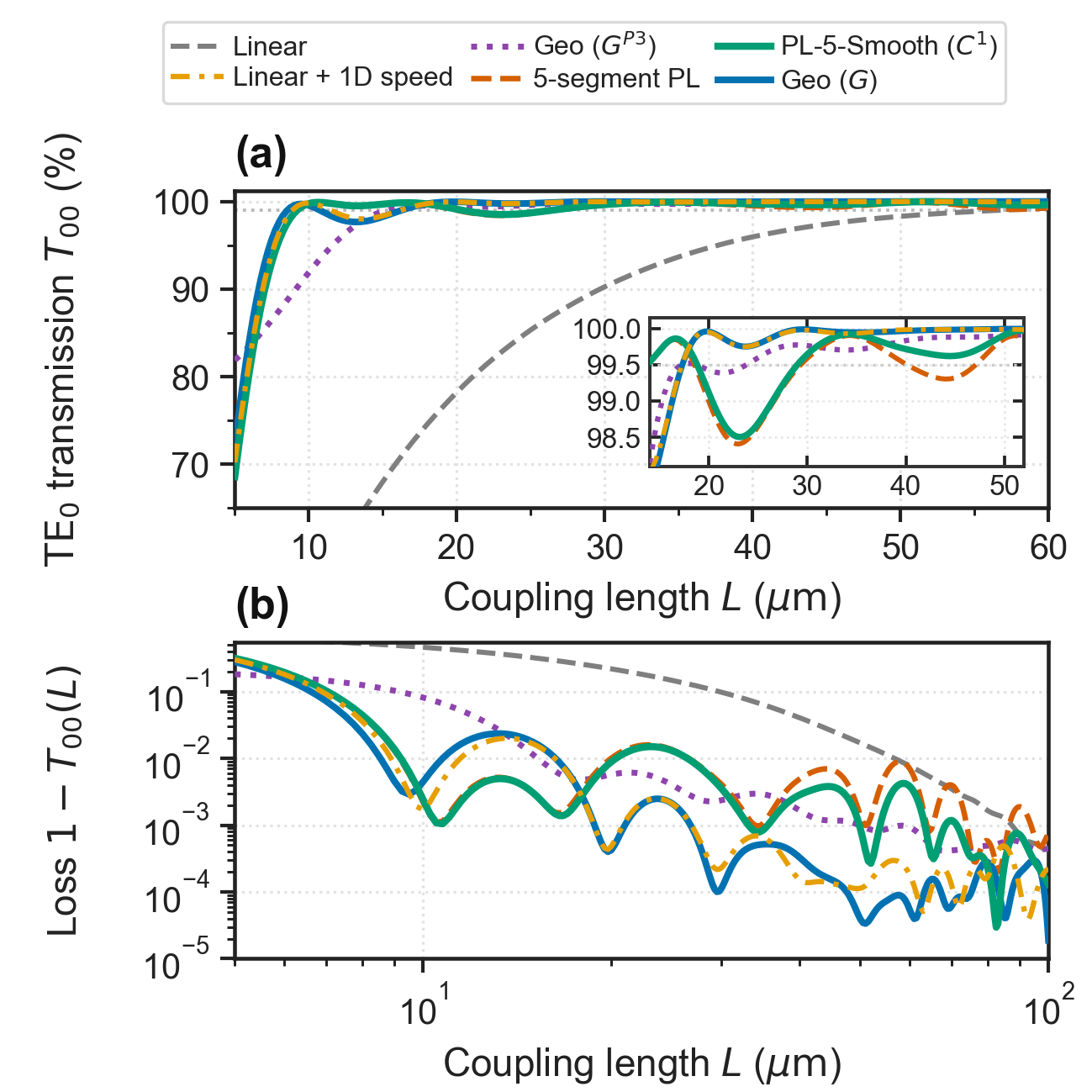}
\caption{Full-cross-section 3D EME results at $\lambda_0 = 1.55\,\mu\mathrm{m}$. (a) Target $\mathrm{TE}_0$ transmission $T_{00}(L)$ (inset: $L = 15\text{--}50\,\mu\mathrm{m}$). (b) Log--log loss $1 - T_{00}(L)$ over $L \in [5, 100]\,\mu\mathrm{m}$, comparing Linear, Linear-1D, Geo ($G^{P3}$), 5-segment PL, $C^1$ PL-5-Smooth, and Geo ($G$).}
\label{fig:eme_core}
\end{figure}

Fig.~\ref{fig:eme_core}(a) compares $T_{00}(L)$ across designs. The linear taper requires $L_{99\%} = 56.9\,\mu\mathrm{m}$ and $L_{99.5\%} = 65.4\,\mu\mathrm{m}$ to sustain $99\%$ and $99.5\%$ transmission. By contrast, Geo ($G$) and Linear-1D shorten $L_{99.5\%}$ by $3.8\times$ to $17.4\,\mu\mathrm{m}$ and $17.3\,\mu\mathrm{m}$, respectively. On the log--log loss plot (Fig.~\ref{fig:eme_core}(b)), PL-5 and Geo ($G^{P3}$) follow the expected $O(L^{-2})$ adiabatic scaling (fitted slopes $-1.8$ and $-1.7$, Section~S5.1), while Geo ($G$) lowers loss by two to three orders of magnitude relative to the linear taper and by roughly one order of magnitude relative to Geo ($G^{P3}$) for $L \ge 20\,\mu\mathrm{m}$. Across all $L \ge 5\,\mu\mathrm{m}$, $R_{\mathrm{tot}}$ stays below $-42\,\mathrm{dB}$ (Fig.~S7), confirming unidirectional propagation; at $L = 20\,\mu\mathrm{m}$, Geo ($G$) reduces forward parasitic loss from $21.8\%$ (Linear) to $0.042\%$.

Comparing PL-5 and PL-5-Smooth in Fig.~\ref{fig:eme_core}(a)--(b) separates chord error from vertex scattering. At $L = 22.5\,\mu\mathrm{m}$, $C^1$ filleting barely changes the primary loss dip ($1.6\%$ to $1.5\%$), identifying it as five-segment chord error (monotonic convergence with $N = 1\dots 9,\infty$ gives Spearman $\rho = 1$ with $J_N$; Fig.~S8(a)). For $L = 40\text{--}50\,\mu\mathrm{m}$, however, sharp PL-5 vertices excite secondary ripples reaching $0.68\%$ at $L = 45\,\mu\mathrm{m}$; $C^1$ filleting caps these ripples below $0.38\%$ and halves sustained $L_{99.5\%}$ from $61.6\,\mu\mathrm{m}$ to $29.1\,\mu\mathrm{m}$. Refining EME to $80$ cells / $45$ modes shifts PL-5 by $\le 0.36\%$ for $L \ge 10\,\mu\mathrm{m}$ (Fig.~S8(b)), and PEC vs.\ PML boundaries agree within $0.47\%$ for PL-5, whereas Geo ($G^{P3}$) diverges by $14.2\%$ at $L = 5\,\mu\mathrm{m}$ with a non-passive PML overshoot ($T_{00} = 1.0007$) due to complex-mode truncation~\cite{ref24} (Section~S5.1). Open-boundary 3D FDTD is therefore required to quantify radiation loss.

\subsection{Open-Boundary 3D FDTD Verification and Cladding Radiation}

\begin{figure}[!t]
\centering
\includegraphics[width=0.92\columnwidth]{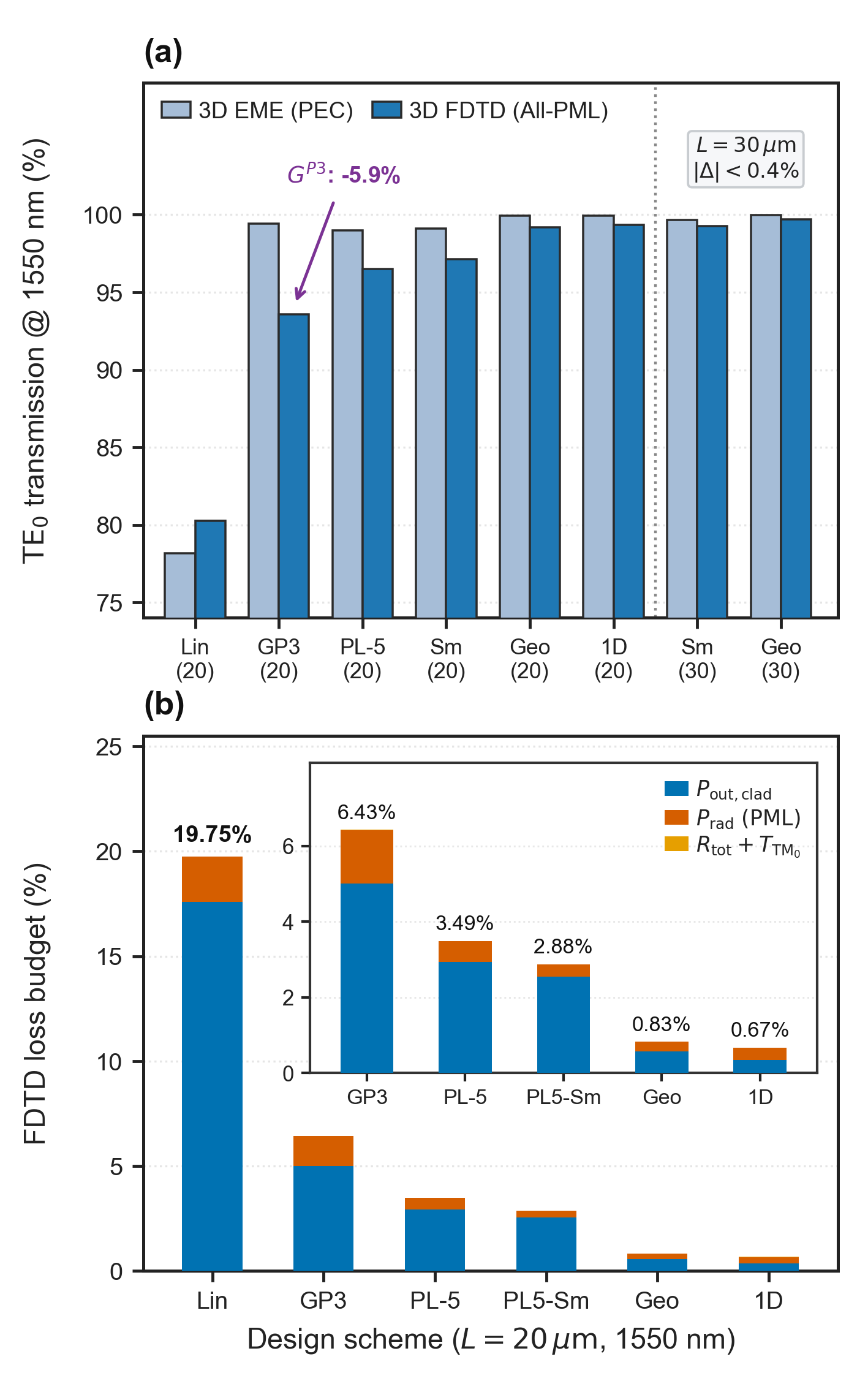}
\caption{Open-boundary 3D FDTD verification at $\lambda_0 = 1550\,\mathrm{nm}$. (a) 3D EME (PEC) vs.\ 3D FDTD (all-PML): Geo ($G$) and PL-5-Smooth agree within $0.4\%$ at $L = 30\,\mu\mathrm{m}$, whereas Geo ($G^{P3}$) drops by $5.9\%$ at $L = 20\,\mu\mathrm{m}$. (b) Five-channel FDTD loss budget at $L = 20\,\mu\mathrm{m}$, showing $5.5\times$ lower $P_{\mathrm{rad}}$ for Geo ($G$) than Geo ($G^{P3}$) and a $42\%$ $P_{\mathrm{rad}}$ reduction from PL-5 to PL-5-Smooth.}
\label{fig:fdtd}
\end{figure}

We ran 20 all-PML 3D FDTD simulations ($1500\text{--}1600\,\mathrm{nm}$, no symmetry BCs; Table~S1), partitioning the normalized input power into five channels:
\begin{equation}
1 = T_{\mathrm{TE}_0} + T_{\mathrm{TM}_0} + P_{\mathrm{out,clad}} + R_{\mathrm{tot}} + P_{\mathrm{rad}},
\label{eq:fdtd_budget}
\end{equation}
where $P_{\mathrm{out,clad}} = T_{\mathrm{flux}} - T_{\mathrm{TE}_0} - T_{\mathrm{TM}_0}$ is forward cladding/higher-order power and $P_{\mathrm{rad}} = 1 - T_{\mathrm{flux}} - R_{\mathrm{tot}}$ is lateral PML radiation (Table~\ref{tab:fdtd}, Fig.~\ref{fig:fdtd}).

\begin{table*}[!t]
\centering
\caption{Cross-Solver Comparison (3D EME vs.\ Open-Boundary 3D FDTD at $\lambda_0 = 1550\,\mathrm{nm}$), Five-Channel Power Budget, and $1500\text{--}1600\,\mathrm{nm}$ Broadband Performance}
\label{tab:fdtd}
\renewcommand{\arraystretch}{1.12}
\setlength{\tabcolsep}{4.5pt}
\scriptsize
\begin{tabular}{lcccccccc}
\toprule
\textbf{Scheme \& Length $L$} & \textbf{EME $T_{00}$} & \textbf{FDTD $T_{\mathrm{TE}_0}$} & \textbf{FDTD$-$EME} & \textbf{$P_{\mathrm{out,clad}}$} & \textbf{$R_{\mathrm{tot}}$ [\%] (dB)} & \textbf{$P_{\mathrm{rad}}$ (PML)} & \textbf{$\mathrm{XT}_{\mathrm{TM}}$} & \textbf{$100\,\mathrm{nm}$ Min / Max $T_{\mathrm{TE}_0}$} \\
 & \textbf{[\%]} & \textbf{[\%]} & \textbf{[\%]} & \textbf{[\%]} & & \textbf{[\%]} & \textbf{[dB]} & \textbf{[\%]} \\
\midrule
Linear ($20\,\mu\mathrm{m}$) & $78.18$ & $80.25$ & $+2.06$ & $17.59$ & $0.000$ ($-65.7$) & $2.16$ & $-104.0$ & $74.86$ / $84.96$ \\
Linear-1D ($20\,\mu\mathrm{m}$) & $99.95$ & $99.33$ & $-0.62$ & $0.34$ & $0.005$ ($-42.9$) & $0.32$ & $-103.5$ & $98.99$ / $99.39$ \\
Geo ($G$) ($20\,\mu\mathrm{m}$) & $99.96$ & $99.17$ & $-0.79$ & $0.57$ & $0.002$ ($-48.1$) & $0.26$ & $-100.2$ & $98.70$ / $99.23$ \\
PL-5 ($20\,\mu\mathrm{m}$) & $98.99$ & $96.51$ & $-2.48$ & $2.93$ & $0.002$ ($-46.4$) & $0.56$ & $-107.8$ & $96.38$ / $97.33$ \\
PL-5-Smooth ($20\,\mu\mathrm{m}$) & $99.11$ & $97.12$ & $-1.99$ & $2.55$ & $0.006$ ($-42.5$) & $0.32$ & $-102.1$ & $96.94$ / $97.86$ \\
Geo ($G^{P3}$) ($20\,\mu\mathrm{m}$) & $99.43$ & $93.57$ & $-5.86$ & $5.01$ & $0.010$ ($-40.0$) & $1.41$ & $-106.4$ & $88.20$ / $95.99$ \\
\midrule
Geo ($G$) ($30\,\mu\mathrm{m}$) & $99.99$ & $99.71$ & $-0.28$ & $0.05$ & $0.004$ ($-43.5$) & $0.23$ & $-105.9$ & $99.48$ / $99.71$ \\
PL-5-Smooth ($30\,\mu\mathrm{m}$, Base) & $99.65$ & $99.27$ & $-0.38$ & $0.44$ & $0.000$ ($-53.8$) & $0.29$ & $-98.8$ & $98.86$ / $99.28$ \\
PL-5-Smooth ($30\,\mu\mathrm{m}$, Fine) & $99.65$ & $99.45$ & $-0.20$ & $0.41$ & $0.000$ ($-54.8$) & $0.15$ & $-107.2$ & $99.12$ / $99.47$ \\
\bottomrule
\end{tabular}
\end{table*}

\begin{figure}[!t]
\centering
\includegraphics[width=0.92\columnwidth]{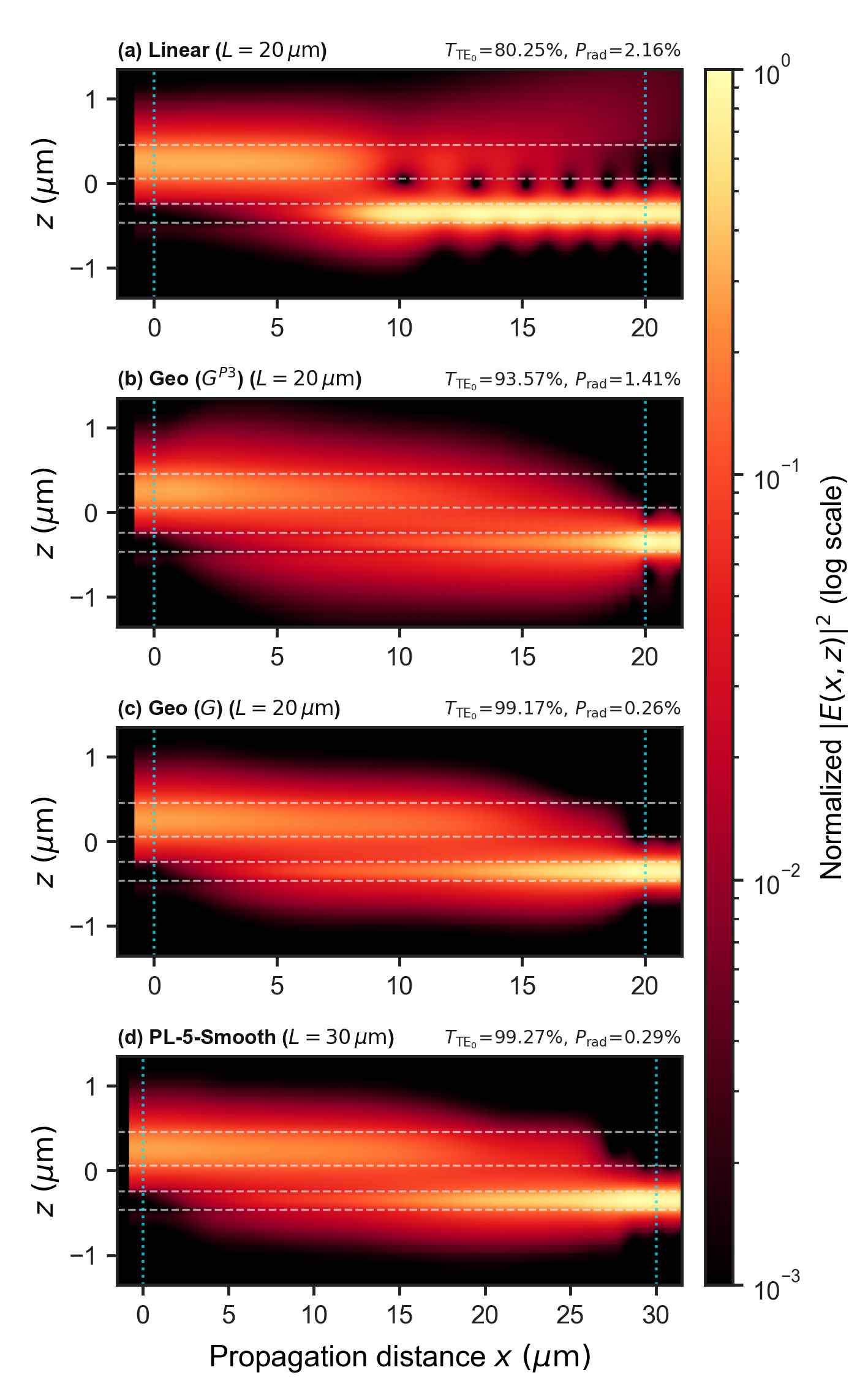}
\caption{Longitudinal $XZ$ ($y = 0$) normalized $|E(x, z)|^2$ at $1550\,\mathrm{nm}$ from open-boundary 3D FDTD (log scale $10^{-3}\text{--}10^{0}$; dashed lines mark cores, dotted lines mark $x = 0, L$). (a) Linear ($20\,\mu\mathrm{m}$): strong modal beating and leakage. (b) Geo ($G^{P3}$) ($20\,\mu\mathrm{m}$): pronounced vertical expansion beyond $z = \pm 1\,\mu\mathrm{m}$. (c) Geo ($G$) ($20\,\mu\mathrm{m}$): tightly confined transfer. (d) PL-5-Smooth ($30\,\mu\mathrm{m}$): smooth transfer across all four $C^1$ junctions.}
\label{fig:fields}
\end{figure}

Table~\ref{tab:fdtd} and Figs.~\ref{fig:fdtd}--\ref{fig:fields} expose the failure of truncated-mode optimization in open waveguides. Although closed-box EME predicts $99.43\%$ for Geo ($G^{P3}$) at $L = 20\,\mu\mathrm{m}$, all-PML FDTD drops by $5.9\%$ to $93.57\%$, with $P_{\mathrm{rad}} = 1.41\%$ ($5.5\times$ that of Geo ($G$)) and transmission falling to $88.2\%$ (insertion loss $\mathrm{IL} = 0.55\,\mathrm{dB}$) at $1600\,\mathrm{nm}$ (Fig.~\ref{fig:tolerances}(a)). Across the six $20\,\mu\mathrm{m}$ designs, $J(G)$ correlates strongly with $P_{\mathrm{rad}}$ (Spearman $\rho = 0.90$), whereas $J(G^{P3})$ yields only $\rho = 0.32$.

At $L = 20\,\mu\mathrm{m}$, Linear-1D already lifts FDTD transmission from $80.25\%$ to $99.33\%$ because the diagonal avoids the cutoff corner; full 2D routing (Geo ($G$)) further lowers $P_{\mathrm{rad}}$ ($0.32\% \to 0.26\%$) and $R_{\mathrm{tot}}$ ($0.005\% \to 0.002\%$), and reaches $99.71\%$ ($\mathrm{IL} = 0.013\,\mathrm{dB}$) at $L = 30\,\mu\mathrm{m}$. For PL-5 at $L = 20\,\mu\mathrm{m}$, $C^1$ filleting raises FDTD transmission from $96.51\%$ to $97.12\%$ and cuts $P_{\mathrm{rad}}$ by $42\%$ ($0.56\% \to 0.32\%$, Fig.~\ref{fig:fdtd}(b)), confirming vertex radiation suppression. At $L = 30\,\mu\mathrm{m}$, PL-5-Smooth reaches $99.27\%$ (within $0.38\%$ of EME), rising to $99.45\%$ ($P_{\mathrm{rad}} = 0.15\%$, EME--FDTD gap $0.20\%$) on a refined $15\,\mathrm{nm}$ core mesh and $\pm 4\,\mu\mathrm{m}$ domain (Section~S5.2).

The $XZ$ field maps in Fig.~\ref{fig:fields} corroborate these budgets: Linear exhibits strong supermode beating (Fig.~\ref{fig:fields}(a)) and Geo ($G^{P3}$) expands vertically beyond $z = \pm 1\,\mu\mathrm{m}$ with exit radiation (Fig.~\ref{fig:fields}(b)), whereas Geo ($G$) and PL-5-Smooth maintain tight confinement and low rear-cladding background ($<10^{-3}$) across all $C^1$ junctions (Fig.~\ref{fig:fields}(c)--(d)).

\subsection{Broadband Performance and Fabrication Tolerances}

\begin{figure}[!t]
\centering
\includegraphics[width=0.92\columnwidth]{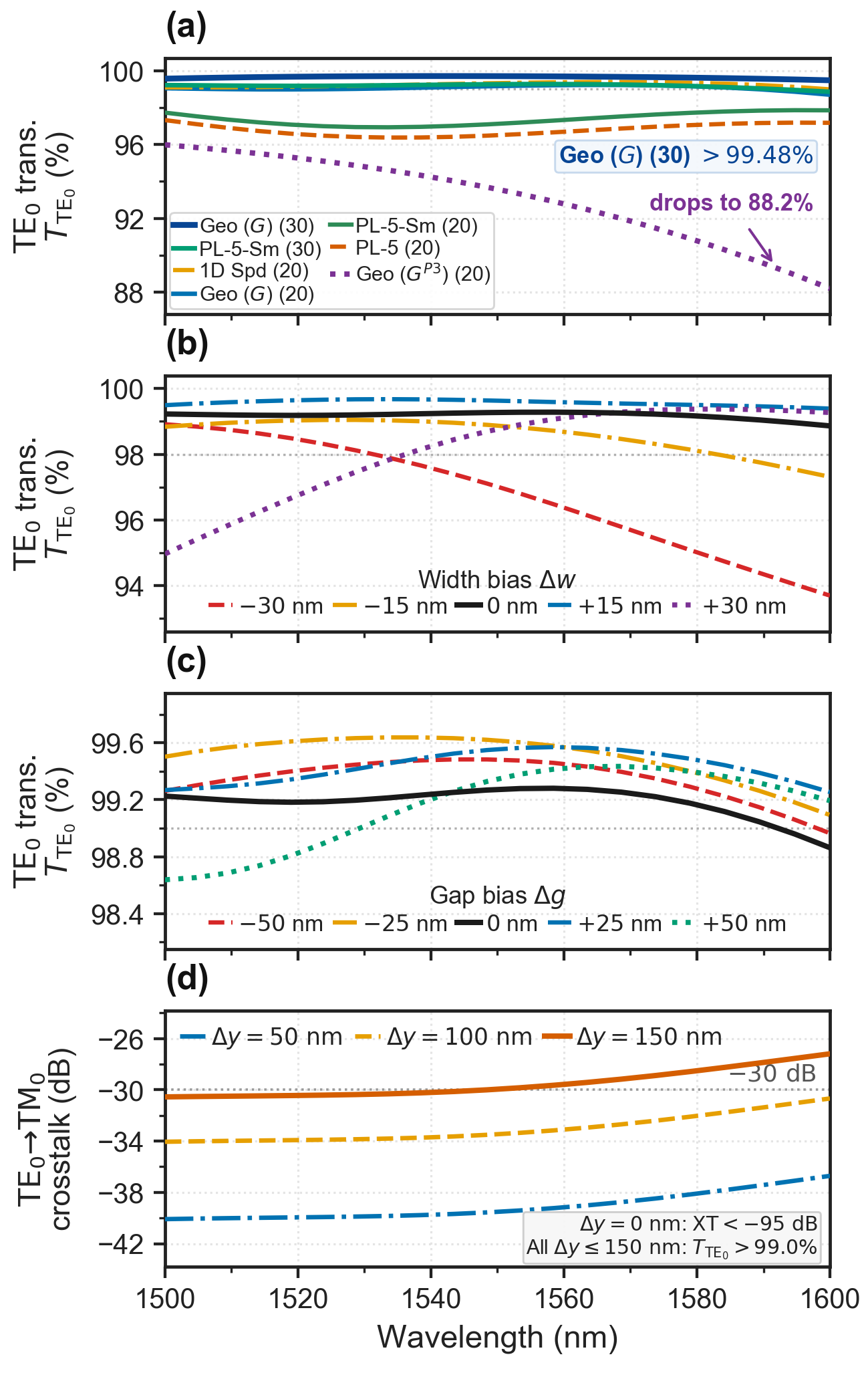}
\caption{Open-boundary 3D FDTD broadband spectra and tolerances across $1500\text{--}1600\,\mathrm{nm}$. (a) $\mathrm{TE}_0$ transmission spectra across core designs. (b) Uniform width bias $\Delta w \in [-30, +30]\,\mathrm{nm}$ on $30\,\mu\mathrm{m}$ PL-5-Smooth. (c) Interlayer gap bias $\Delta g \in [-50, +50]\,\mathrm{nm}$. (d) Lateral overlay crosstalk ($\mathrm{TE}_0 \to \mathrm{TM}_0$) for $\Delta y \in \{50, 100, 150\}\,\mathrm{nm}$.}
\label{fig:tolerances}
\end{figure}

Across the $1500\text{--}1600\,\mathrm{nm}$ window (Fig.~\ref{fig:tolerances}(a), Table~\ref{tab:fdtd}), $30\,\mu\mathrm{m}$ Geo ($G$) sustains $T_{\mathrm{TE}_0} \ge 99.48\%$ ($\mathrm{IL} \le 0.022\,\mathrm{dB}$, $R_{\mathrm{tot}} \le -40\,\mathrm{dB}$), while $30\,\mu\mathrm{m}$ PL-5-Smooth maintains $98.86\%\text{--}99.28\%$ ($\mathrm{IL} \le 0.05\,\mathrm{dB}$) with broadband $R_{\mathrm{tot}} \le -42.5\,\mathrm{dB}$ and aligned crosstalk $\le -95.6\,\mathrm{dB}$.

Three CMOS process variations were evaluated on $30\,\mu\mathrm{m}$ PL-5-Smooth (Fig.~\ref{fig:tolerances}(b)--(d); complete 12-case data in Table~S6). For uniform width etch bias ($\Delta w \in [-30, +30]\,\mathrm{nm}$, Fig.~\ref{fig:tolerances}(b)), $\mathrm{IL}$ at $1550\,\mathrm{nm}$ stays within $0.049\,\mathrm{dB}$ across $\pm 15\,\mathrm{nm}$ ($T_{\mathrm{TE}_0} \ge 97.3\%$ over $100\,\mathrm{nm}$) and reaches $0.132\,\mathrm{dB}$ at $\pm 30\,\mathrm{nm}$, with a scale-invariant red-shift as cores widen. For spacer thickness bias ($\Delta g \in [-50, +50]\,\mathrm{nm}$, Fig.~\ref{fig:tolerances}(c)), $T_{\mathrm{TE}_0}$ stays within $99.34\%\text{--}99.61\%$ at $1550\,\mathrm{nm}$ ($\mathrm{IL} \le 0.029\,\mathrm{dB}$) and $\ge 98.64\%$ across $100\,\mathrm{nm}$ ($\mathrm{IL} \le 0.059\,\mathrm{dB}$) over the full $100\,\mathrm{nm}$ planarization range. For lateral overlay misalignment ($\Delta y \le 150\,\mathrm{nm}$, Fig.~\ref{fig:tolerances}(d)), breaking $y = 0$ mirror symmetry (Section~S1.3) yields worst-case broadband crosstalk $\mathrm{XT}_{\mathrm{TM}} = -30.7\,\mathrm{dB}$ at $\Delta y = 100\,\mathrm{nm}$ ($-27.2\,\mathrm{dB}$ at $150\,\mathrm{nm}$), while $T_{\mathrm{TE}_0}$ remains $>99.05\%$ across $100\,\mathrm{nm}$. Fitting $T_{\mathrm{TM}_0} \propto (\Delta y)^p$ gives $p = 2.01$ at $1550\,\mathrm{nm}$ ($2.00$ at $1500/1600\,\mathrm{nm}$; Table~S6), confirming first-order symmetry-breaking perturbation.

% =========================================================================
\section{Conclusion}
% =========================================================================

We have established a continuous-$\mathbf{H}_t$ geometric framework for designing compact, adiabatic $\mathrm{Si}_3\mathrm{N}_4$/$\mathrm{Si}$ interlayer waveguide couplers. By exploiting magnetic-field continuity across dielectric interfaces, the resulting metric $G$ eliminates moving-boundary singularities and mode-truncation seams while remaining closely aligned with the three-mode Poynting metric. Crucially, open-boundary 3D FDTD simulations confirm that preserving continuum sensitivity is essential in open high-index-contrast waveguides: truncated three-mode optimization steers into a weakly confined false optimum whose transmission drops from $99.43\%$ in EME to $93.6\%$ in FDTD, whereas the continuous-$\mathbf{H}_t$ geodesic maintains tight confinement and suppresses radiation.

Combining length-independent 2D geodesic routing, closed-form KKT segment allocation, and local corner filleting yields a mask-compatible five-segment coupler that cleanly separates and suppresses both chord discretization error and corner scattering. At $L = 30\,\mu\mathrm{m}$, this five-segment coupler achieves an insertion loss below $0.05\,\mathrm{dB}$ and back-reflection below $-42.5\,\mathrm{dB}$ across $1500\text{--}1600\,\mathrm{nm}$. It maintains $<0.05\,\mathrm{dB}$ loss at $1550\,\mathrm{nm}$ over $\pm 15\,\mathrm{nm}$ width biases and $\pm 50\,\mathrm{nm}$ spacer variations, with polarization crosstalk $<-30.7\,\mathrm{dB}$ for lateral offsets up to $100\,\mathrm{nm}$. More broadly, relying solely on the fundamental $\mathbf{H}_t$ field, this geometric framework readily generalizes to dispersive, lossy, and polarization-insensitive multilayer photonic devices.

% =========================================================================
% REFERENCES
% =========================================================================
\bibliographystyle{IEEEtran}
\bibliography{References}

\end{document}